\documentclass{ws-ijmpe}
\usepackage{textcomp}
\usepackage[super,compress]{cite}
\usepackage[colorlinks=true,linkcolor=blue]{hyperref}
\hypersetup{colorlinks=true, citecolor=black, urlcolor=black}
\renewcommand{\trimmarks}{}
\begin{document}

\title{Heavy Flavor and Strange Hadron Production in $p{+}p$ Collisions at \newline $\sqrt{s}=200\,\mathrm{GeV}$ with sPHENIX}

\author{Adeeb Saed, for the sPHENIX Collaboration}

\address{Physics Department, Lehigh University, 27 Memorial Drive West\\
Bethlehem, Pennsylvania 18015, United States of America\\
acs422@lehigh.edu}

\maketitle

\begin{abstract}
The sPHENIX experiment at RHIC, designed to study quark-gluon plasma produced in heavy ion collisions, has collected unprecedented samples of unbiased $p{+}p$ collisions at $\sqrt{s}=200\,\mathrm{GeV}$ using the streaming readout capabilities of its tracking detectors. During RHIC operations between 2023 and 2026, these capabilities enabled large minimum-bias datasets for precision measurements of strange and heavy-flavor hadron production in both small and large collision systems. These measurements provide insight into hadron formation and the interplay between soft and hard QCD processes. Studies of identified particle production, hadron yield ratios, and multiplicity-dependent observables are sensitive to color reconnection, co-mover interactions, and baryon enhancement. In the heavy-flavor sector, measurements of open charm and bottom production probe the hadronization of heavy quarks in a kinematic regime complementary to that explored at the LHC, providing important constraints on models of heavy-flavor production and fragmentation. This contribution presents the status and prospects of strange and heavy-flavor measurements in $p{+}p$ collisions with sPHENIX, including ongoing studies of strange hadron production and heavy-flavor hadron yield ratios. These datasets support future measurements of hadronization and QCD dynamics at RHIC and provide experience with data-taking and analysis techniques relevant to streaming readout at the Electron-Ion Collider.
\end{abstract}

\section{Introduction}

Understanding how quarks form into hadrons is a central problem in quantum chromodynamics. Measurements of hadrons in $p{+}p$ collisions provide a means of studying this process and its dependence on quark flavor, transverse momentum, and the surrounding particle environment. They also provide a reference for interpreting hadron production in nuclear collisions. Baryon-to-meson ratios are particularly sensitive to the mechanisms governing hadron formation. Enhanced baryon production relative to conventional fragmentation expectations can indicate contributions from color reconnection, multiparton interactions, or recombination. Measurements in both the strange and charm sectors offer complementary tests of these mechanisms. The ratios $(\mathnormal{\Lambda}^{0}+\overline{\mathnormal{\Lambda}}^{0})/(2K^{0}_{S})$ and $\mathnormal{\Lambda}_{c}^{+}/D^{0}$ both measure baryon production relative to meson production in the strange and charm sectors, respectively. \\ 

\newpage

\noindent Designed to investigate jets, quarkonia, and heavy-flavor production at RHIC, sPHENIX combines precision tracking with electromagnetic and hadronic calorimetry.\cite{sPHENIXProposal} Its large, unbiased $p{+}p$ streaming dataset at $\sqrt{s}=200\,\mathrm{GeV}$ provides an opportunity to investigate both strange and charm baryon-to-meson ratios. This collision energy complements measurements at the Large Hadron Collider and allows direct comparison with earlier RHIC results. This contribution summarizes the strange- and open-charm reconstruction capabilities, the statistical reach enabled by streaming readout, and the work towards corrected baryon-to-meson measurements. 

\section{Tracking and Streaming Readout}

The sPHENIX tracking system operates within a $1.4\,\mathrm{T}$ solenoidal magnetic field and combines four detector subsystems.\cite{sPHENIXTDR} The three-layer MAPS-based vertex detector (MVTX) provides precise measurements close to the interaction point for primary- and secondary-vertex reconstruction. The two-layer intermediate silicon tracker (INTT) provides additional spatial measurements and timing information for bunch-crossing identification. The time projection chamber (TPC) supplies the principal measurements for momentum reconstruction. The outer tracking detector (TPOT) provides external space points that support TPC distortion calibrations.\cite{TPOT2024} These subsystems serve complementary roles in reconstructing displaced hadron decays. The silicon detectors constrain track positions near the collision vertex, while the TPC measures track curvature over a larger radial distance. The INTT readout is synchronized with the RHIC bunch-crossing clock, allowing tracks to be associated with individual bunch crossings spaced $106\,\mathrm{ns}$ apart. The TPC also provides useful pion, kaon, and proton separation through specific ionization, which can further suppress combinatorial background. The MVTX, INTT, and TPC provide full azimuthal coverage over the nominal acceptance of $|\eta|$ $<$ 1.1, while the TPOT provides external tracking measurements over a limited acceptance. \\

\begin{figure}[th]
\centering
\includegraphics[width=0.48\linewidth]{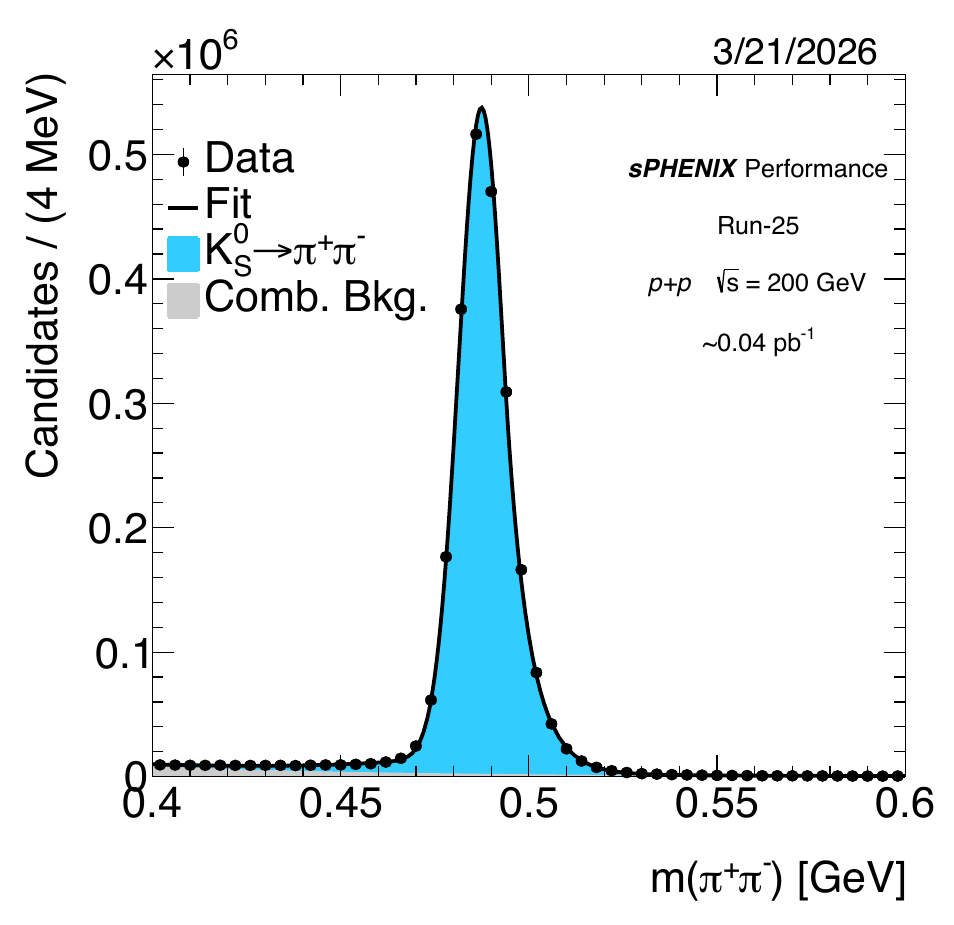}
\hfill
\includegraphics[width=0.50\linewidth]{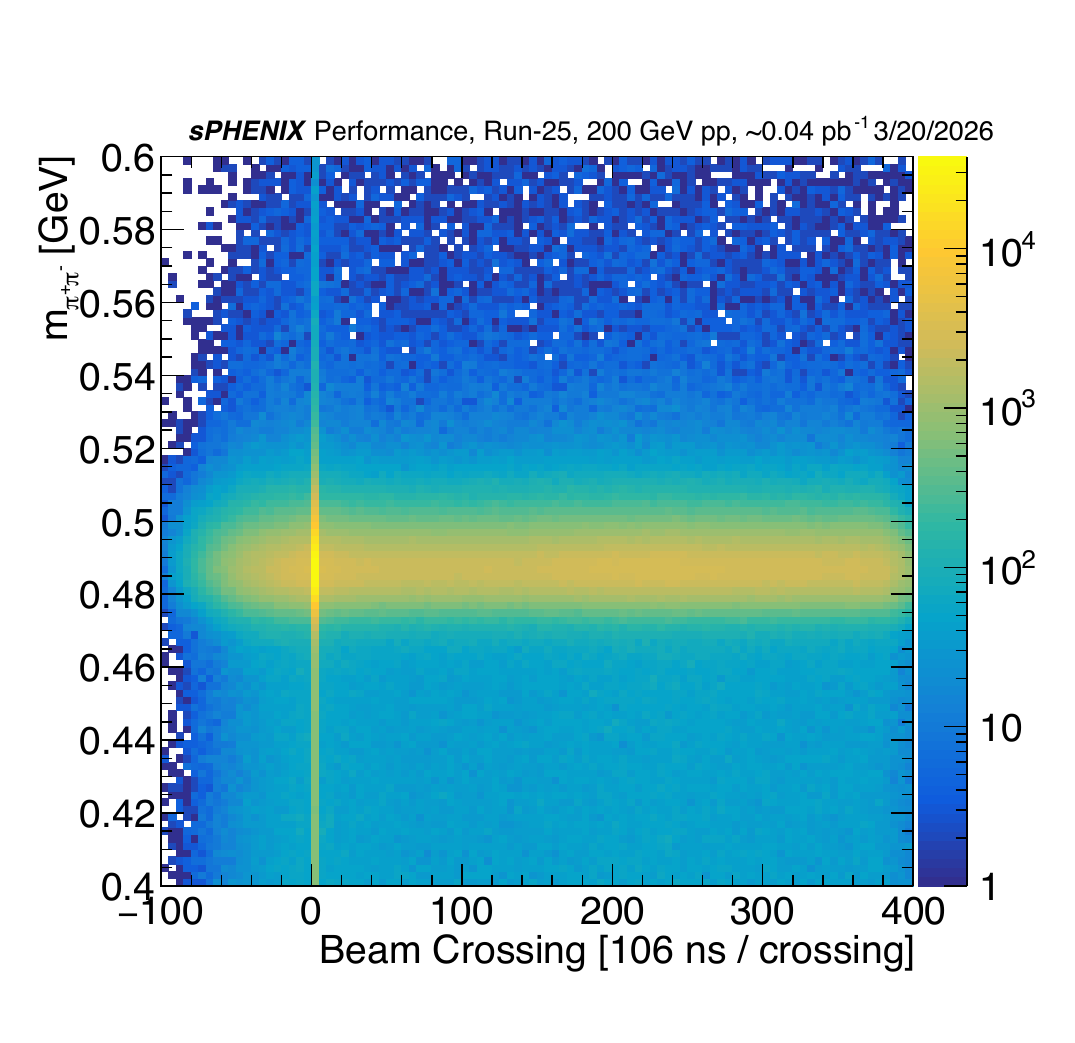}
\medskip
\includegraphics[width=0.48\linewidth]{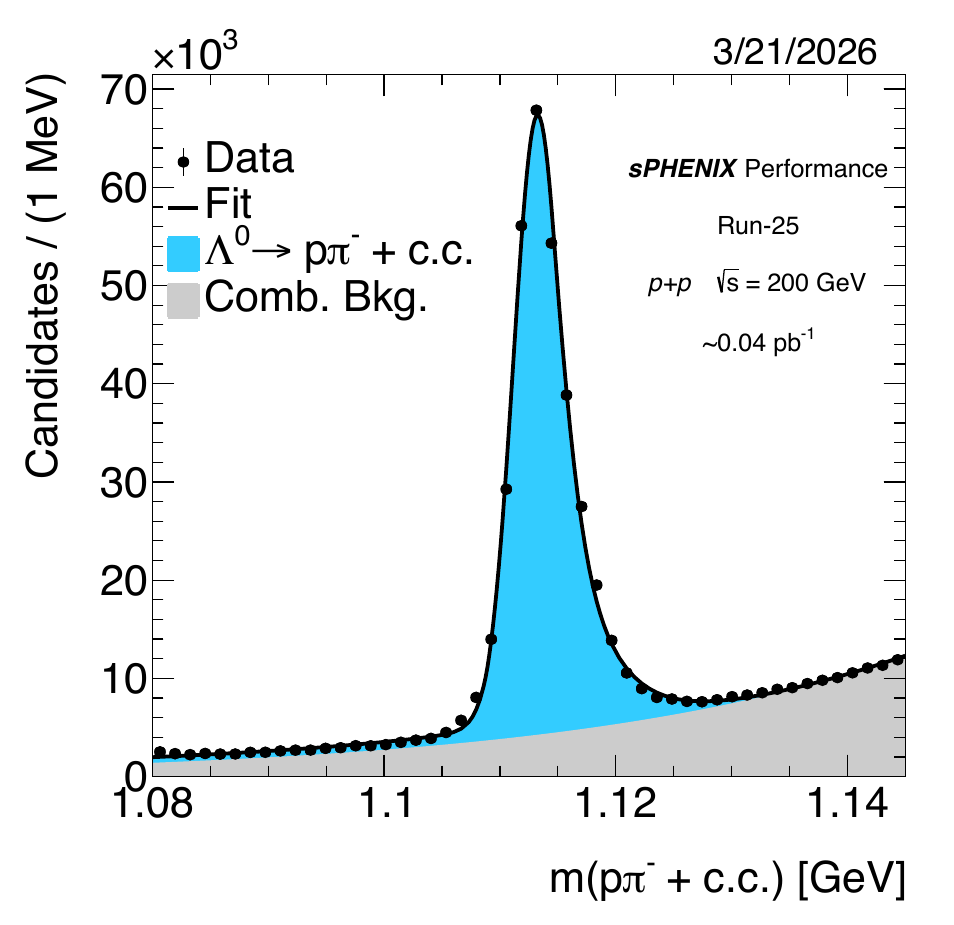}
\hfill
\includegraphics[width=0.50\linewidth]{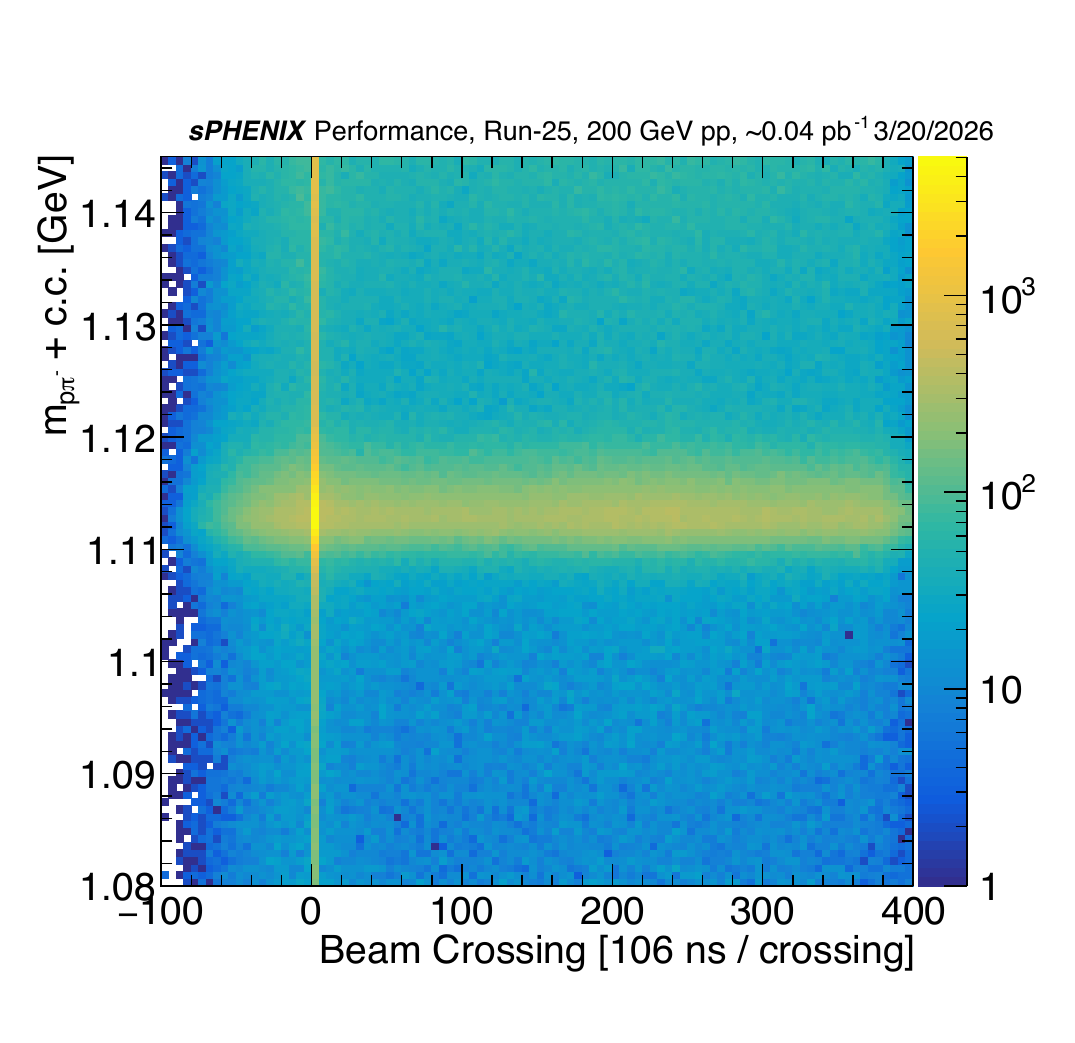}
\caption{Invariant-mass distributions (left) and invariant mass versus bunch crossing (right) for $K^{0}_{S} \rightarrow \pi^{+}\pi^{-}$ (top) and $\mathnormal{\Lambda}^{0} \rightarrow p\pi^{-}$ and its charge-conjugate decay (bottom), reconstructed in $p{+}p$ collisions at $\sqrt{s}=200\,\mathrm{GeV}$ with sPHENIX. The sample corresponds to approximately $0.04\,\mathrm{pb}^{-1}$. The inclusive distributions show the fitted signal and combinatorial-background contributions. Both species exhibit clear mass peaks throughout the extended streaming window, demonstrating reconstruction beyond the triggered bunch crossing at zero.}
\label{fig:strange_invariant_mass_distributions_and_bunch_crossing_dependence}
\end{figure}

\noindent The recorded $p{+}p$ streaming sample corresponds to approximately $11\,\mathrm{pb}^{-1}$. Extended streaming readout retains collisions in bunch crossings beyond the triggered crossing, increasing the sample available for strange- and heavy-flavor analyses without requiring those collisions to satisfy a dedicated photon or jet trigger. In the readout configuration, the streaming window spans approximately 36\,\textup{\textmu s}, compared to the RHIC bunch-crossing spacing of $106\,\mathrm{ns}$. The right-hand panels of Fig.~\ref{fig:strange_invariant_mass_distributions_and_bunch_crossing_dependence} show that the $K^{0}_{S}$ and $\mathnormal{\Lambda}^{0}$ invariant-mass peaks remain visible throughout the streaming window, including crossings other than the one selected by the trigger. The persistence of these peaks supports the stability of strange-hadron reconstruction across the window. Approximately 86\% of the reconstructed $K^{0}_{S}$ candidates in the illustrated sample originate from the streaming portion of the readout. Streaming therefore supplies a substantial fraction of the candidates available for these measurements. 

\section{Strange-Hadron Reconstruction and Ratio Projections}

\noindent Strange and open-charm hadrons are reconstructed using \texttt{KFParticle} \cite{KFParticle} which applies Kalman-filter techniques to determine secondary vertices and parent-candidate properties. Selections based on decay topology distinguish displaced decays from combinations of tracks originating near the primary interaction. This framework accommodates both the centimeter-scale displacements of strange-hadron decays and the shorter displacements characteristic of open-charm decays. \\

\noindent The strange-hadron analysis reconstructs $K^{0}_{S} \rightarrow \pi^{+}\pi^{-}$ and $\mathnormal{\Lambda}^{0} \rightarrow p\pi^{-}$, including the charge-conjugate $\overline{\mathnormal{\Lambda}}^{0}$ decay. Clear signals are observed above combinatorial background in the inclusive invariant-mass distributions. The $K^{0}_{S}$ and $\mathnormal{\Lambda}^{0}$ performance results use approximately $0.04\,\mathrm{pb}^{-1}$ of $p{+}p$ data, corresponding to about six hours of data taking and only a few tenths of a percent of the recorded streaming sample. Both species exhibit identifiable signals in the transverse momentum intervals extending from 0.5 to $4\,\mathrm{GeV}$. Signal extraction in these intervals provides the raw yields needed for a differential strange baryon-to-meson measurement. \\

\begin{figure}[th]
\centerline{\includegraphics[width=0.75\linewidth]{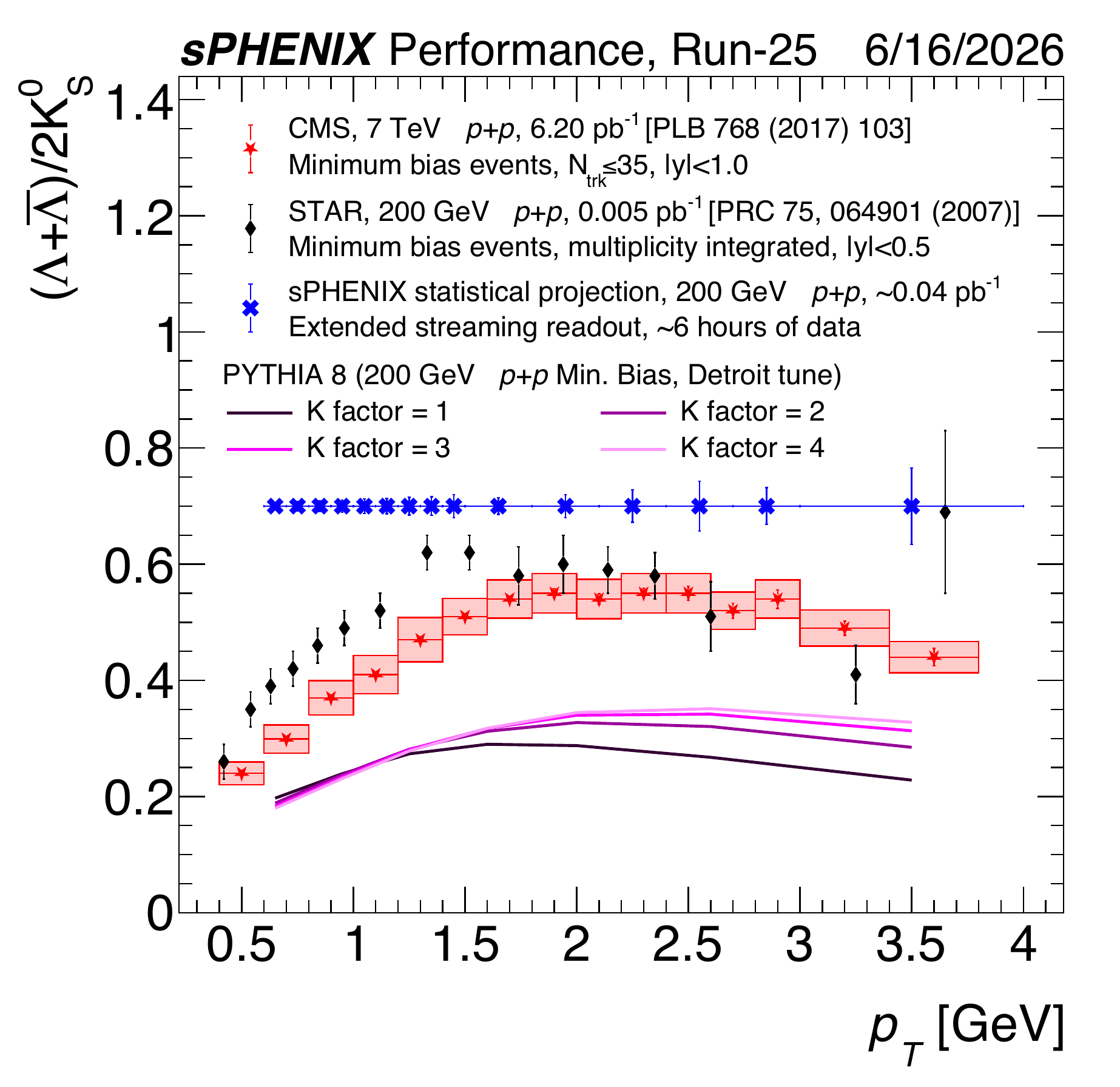}}
\caption{Projected statistical uncertainties for $(\mathnormal{\Lambda}^{0} + \overline{\mathnormal{\Lambda}}^{0})/(2K^{0}_{S})$ using approximately $0.04\,\mathrm{pb}^{-1}$ of sPHENIX $p{+}p$ streaming data at $\sqrt{s}=200\,\mathrm{GeV}$. The sPHENIX markers have arbitrary vertical placement and are not measured ratio values. Published STAR\cite{STAR2007} and CMS\cite{CMS2017} measurements and the PYTHIA-8 Detroit-tune calculations are included for context. The experimental comparisons use different collision energies, acceptances, and event selections.}
\label{fig:strange_ratio}
\end{figure}

\noindent The projected statistical precision of $(\mathnormal{\Lambda}^{0} + \overline{\mathnormal{\Lambda}}^{0})/(2K^{0}_{S})$ is shown in Fig. \ref{fig:strange_ratio}. Even this small subset of the available data provides promising statistical sensitivity over the displayed momentum range. The sPHENIX markers represent projected statistical uncertainties only: their vertical placement is arbitrary and does not represent a measured ratio. Corrected yields require the completion of detector calibrations and corrections for acceptance, tracking efficiency, and topological-selection efficiency. Earlier STAR measurements in $p{+}p$ collisions at $\sqrt{s}=200\,\mathrm{GeV}$ provide a reference at the same collision energy.\cite{STAR2007} The measured strange baryon-to-meson ratio exhibits a broad enhancement at intermediate transverse momentum, with statistical uncertainties increasing toward higher momentum. The projected sPHENIX uncertainties indicate the potential to resolve this structure with improved statistical precision. The comparison also includes CMS measurements in $p{+}p$ collisions at $\sqrt{s}=7\,\mathrm{TeV}$.\cite{CMS2017} These exhibit a qualitatively similar intermediate-momentum enhancement. Differences in collision energy, rapidity acceptance, and event selection must be considered when interpreting the comparison: the STAR result is multiplicity integrated, whereas the displayed CMS sample uses a low-multiplicity selection. The model comparison uses PYTHIA-8 with the Detroit tune.\cite{DetroitTune} The calculations shown in Fig.~\ref{fig:strange_ratio} underestimate the enhancement observed in the reference measurements. Varying the displayed $K$ factor changes the predicted ratio, but none of the calculations reproduce both the magnitude and the shape of the observed enhancement. Extensions to the PYTHIA-8 hadronization model that are absent from the Detroit tune can improve agreement with strange baryon-to-meson ratio measurements at the LHC.\cite{DetroitTune,ChristiansenSkands2015} A corrected sPHENIX measurement will therefore provide a sensitive test of the model description of strange-hadron production at RHIC energy. The larger streaming dataset also offers prospects for studying how the ratio depends on event multiplicity.

\section{Open-Charm Reconstruction and Ratio Projections}

\begin{figure}[th]
\centering
\includegraphics[width=0.48\linewidth]{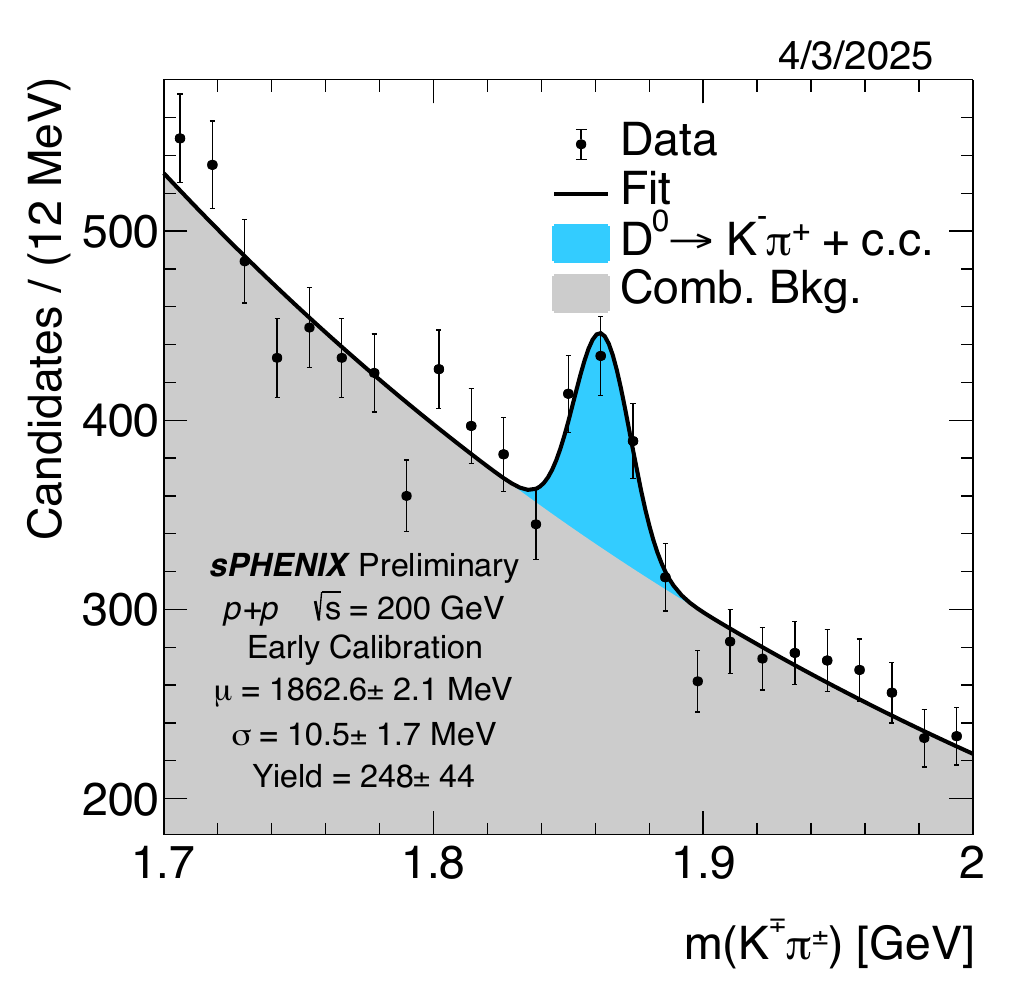}
\includegraphics[width=0.48\linewidth]{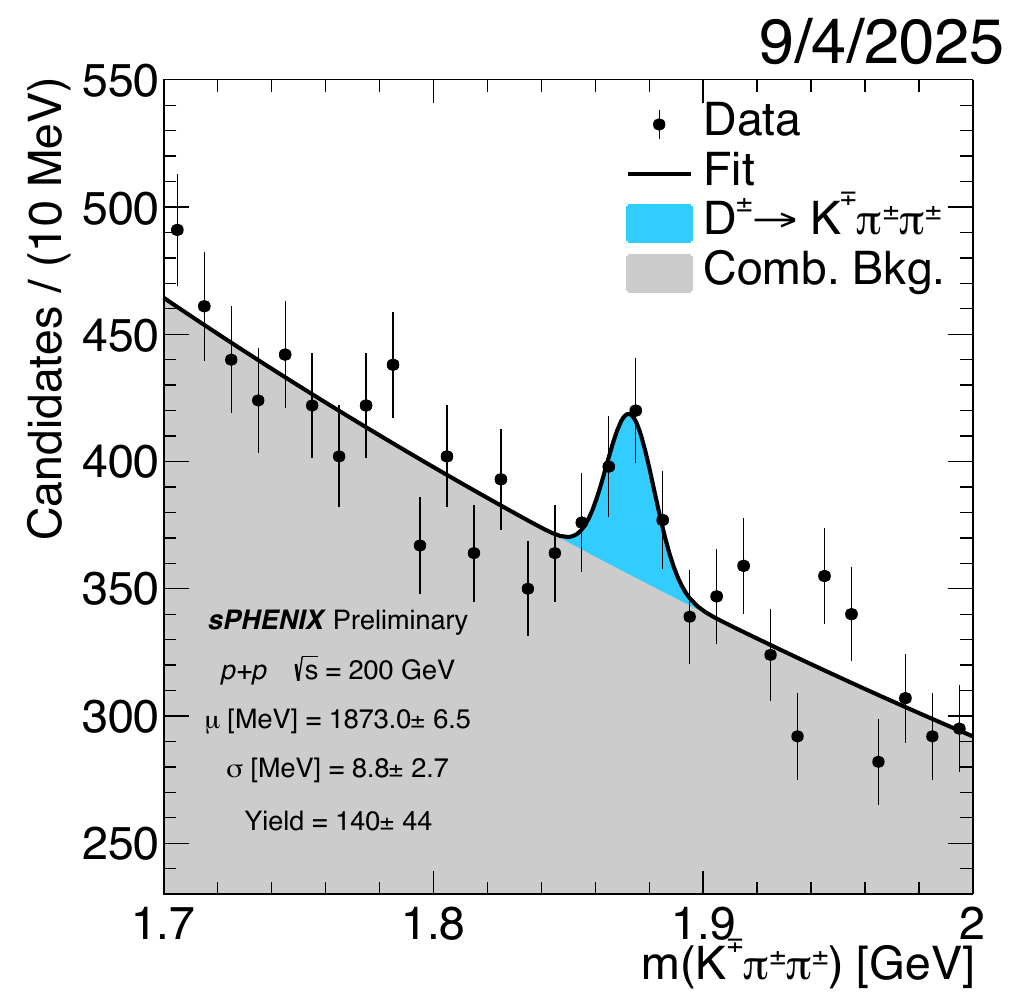}
\includegraphics[width=0.48\linewidth]{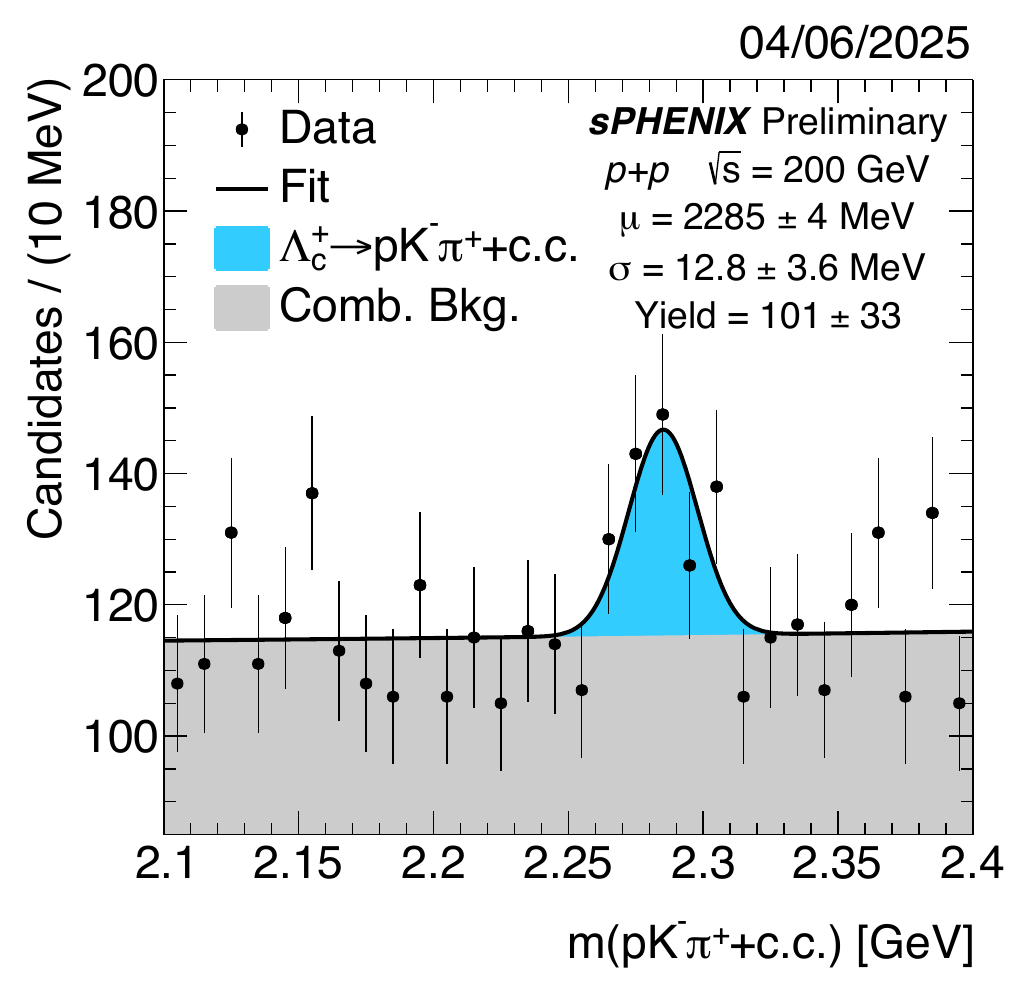}
\caption{Early-calibration invariant-mass distributions for $D^{0} \rightarrow K^{-}\pi^{+}$, $D^{+} \rightarrow K^{-}\pi^{+}\pi^{+}$, and $\mathnormal{\Lambda}^{+}_{c} \rightarrow pK^{-}\pi^{+}$, including charge-conjugate decays, reconstructed using approximately one hour of $p{+}p$ collision data at $\sqrt{s}=200\,\mathrm{GeV}$. The fitted signals demonstrate open-charm meson and baryon reconstruction with sPHENIX. }
\label{fig:charm_invariant_mass}
\end{figure}

\noindent Open-charm reconstruction extends the hadronization program to hadrons containing a heavy quark. The decay channels presented are $D^{0} \rightarrow K^{-}\pi^{+}$, $D^{+} \rightarrow K^{-}\pi^{+}\pi^{+}$, and $\mathnormal{\Lambda}^{+}_{c} \rightarrow pK^{-}\pi^{+}$ together with their charge-conjugate decays. Their short decay lengths place stringent demands on tracking, vertex reconstruction, and background suppression. The early-calibration invariant-mass distributions shown in Fig. \ref{fig:charm_invariant_mass} demonstrate the reconstruction of both charm mesons and baryons.\cite{sPHENIXPerformance} The results, obtained from approximately one hour of $p{+}p$ data, show a $D^{0}$ signal with significance exceeding five standard deviations, a $D^{\pm}$ signal with approximately four-standard-deviation significance, and a $\mathnormal{\Lambda}^{+}_{c}$ signal with about three-standard-deviation significance. These results include the first $D^{\pm}$ and $\mathnormal{\Lambda}_{c}^{+}$ invariant-mass peaks reported in $p{+}p$ collisions at RHIC. These results establish the feasibility of the relevant decay-channel reconstruction, while further calibration and selection optimization are expected to improve the signal extraction. They provide the experimental foundation for a future $\mathnormal{\Lambda}^{+}_{c}/D^{0}$ measurement in $p{+}p$ collisions at RHIC. \\

\begin{figure}[th]
\centerline{\includegraphics[width=0.7\linewidth]{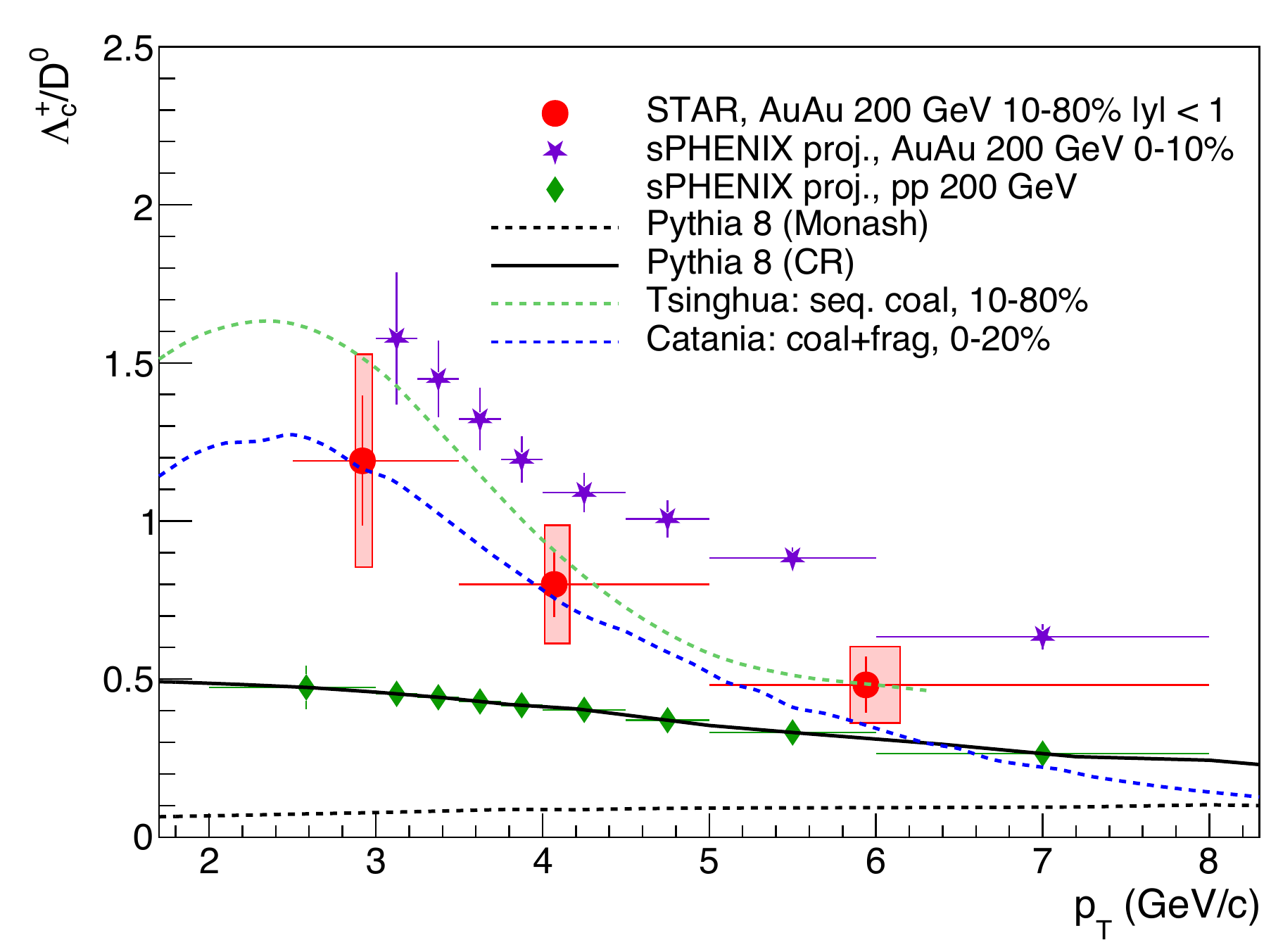}}
\caption{Projected sPHENIX sensitivity to $\mathnormal{\Lambda}^{+}_{c}/D^{0}$ as a function of transverse momentum in $p{+}p$ collisions at $\sqrt{s}=200\,\mathrm{GeV}$, compared with the PYTHIA-8 Monash and color reconnection calculations. The figure also includes STAR Au+Au measurements,\cite{STARLambdaC} sPHENIX Au+Au projections, and heavy-ion model calculations. The $p{+}p$ points represent a projection, not a measured ratio.}
\label{fig:charm_ratio}
\end{figure}

\noindent The charm baryon-to-meson ratio $\mathnormal{\Lambda}^{+}_{c}/D^{0}$ is sensitive to the relative probability for charm quarks to form baryons and mesons. The PYTHIA-8 calculations presented in Fig.~\ref{fig:charm_ratio} illustrate the potential discrimination between hadronization scenarios. The displayed color-reconnection calculation predicts substantially greater charm-baryon production than the Monash-tune calculation.\cite{MonashTune} The projected sPHENIX statistical precision indicates sensitivity to this difference over a broad transverse momentum range. The figure also includes the STAR measurement of the charm baryon-to-meson ratio in Au+Au collisions at $\sqrt{s_{\mathrm{NN}}}=200\,\mathrm{GeV}$,\cite{STARLambdaC} together with sPHENIX Au+Au projections and heavy-ion model calculations. A $p{+}p$ measurement at the same collision energy will establish an essential reference for interpreting charm-baryon production in nuclear collisions. Together, the strange and charm ratios will test whether models consistently describe baryon formation across different quark flavors. 

\section{Calibration and the Path to Corrected Measurements}

\noindent The transition from reconstructed mass peaks to precise yield measurements requires accurate detector calibration and reconstruction-efficiency corrections. TPC distortions are particularly important because they affect reconstructed track positions, momenta, distances of closest approach, and invariant masses. Their correction therefore directly influences the separation of displaced strange- and charm-hadron decays from combinatorial background. Static distortions, average space-charge distortions, and fluctuations around the average space-charge distribution contribute to the overall TPC distortion field. Static distortions arise from electric- and magnetic-field imperfections and detector misalignment. Space charge accumulates through primary ionization and ion backflow from gas amplification, while variations in collision activity introduce time-dependent fluctuations. \\

\noindent Complementary calibration approaches constrain these effects. A diffuse ultraviolet laser illuminates known patterns on the TPC central membrane, providing measurements of the distortion accumulated over the electron drift path. Track residuals relative to trajectories constrained by the MVTX, INTT, and TPOT provide local information about the distortion field within the available acceptance.\cite{TPOT2024} Digital-current measurements record the charge collected at the TPC readout and provide information related to the spatial and temporal distribution of ion backflow. Detector modeling and machine-learning techniques are in development to translate the digital current information into distortion maps. 

\noindent The transverse distance-of-closest-approach resolution differs between streaming data with preliminary alignment and simulation. Further alignment and distortion corrections are expected to improve this performance and strengthen displaced-vertex selections. Baryon-to-meson measurements additionally require controlled momentum and specific-ionization calibration, signal extractions, and relative acceptance and reconstruction efficiencies for the two species. 

\section{Summary}

The sPHENIX $p{+}p$ streaming dataset at $\sqrt{s}=200\,\mathrm{GeV}$ enables a substantial strange- and open-charm hadron program at RHIC. Reconstructed tracks and strange-hadron signals persist throughout the extended streaming window, demonstrating the value of retaining collisions beyond the triggered crossing. Clear $K^{0}_{S}$ and $\mathnormal{\Lambda}^{0}$ signals, including differential reconstruction up to $4\,\mathrm{GeV}$, establish the basis for a statistically precise strange baryon-to-meson measurement using only a small fraction of the recorded data. Early $D^{0}$, $D^{\pm}$, and $\mathnormal{\Lambda}^{+}_{c}$ signals demonstrate open-charm reconstruction and support the goal of the first $\mathnormal{\Lambda}^{+}_{c}/D^{0}$ measurement in $p{+}p$ collisions at RHIC. The projected ratio measurements offer sensitivity to competing descriptions of hadronization. Improvements to detector calibrations and efficiency corrections will allow these reconstruction capabilities to be translated into constraints on strange- and charm-hadron production mechanisms.

\section{Acknowledgements}

This work was supported by the U.S. Department of Energy Award No. DE-SC0023491. 

\bibliographystyle{ws-ijmpe}
\bibliography{references}

\end{document}